# Deep machine learning interatomic potential for vanadium oxide

Jemal Yimer Damte[‡*], Hassan Ataalite[‡] and Jiri Houska

[‡] These authors contributed equally.

*Department of Physics and NTIS – European Centre of Excellence, University of West Bohemia in Pilsen, Univerzitni 8, 301 00 Pilsen, Czech Republic*

[*]*corresponding author, email damtejem@fav.zcu.cz*

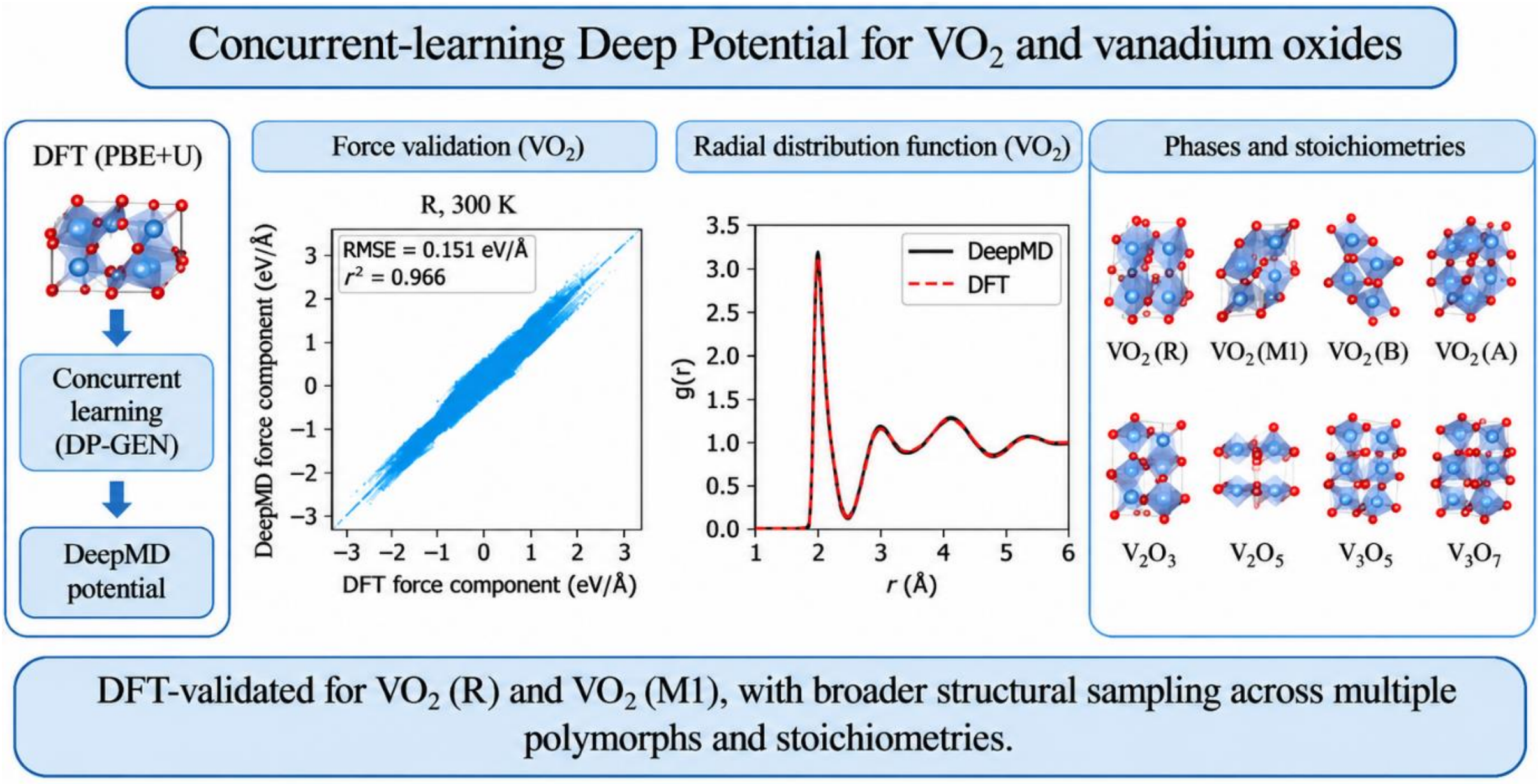

## Highlights

- A Deep Potential model was developed for $VO_2$ using concurrent learning.
- DFT-level energy and force accuracy was achieved for $VO_2$ (R) and $VO_2$ (M1).
- The model reproduces key structural and finite-temperature properties of $VO_2$.
- Training spans multiple $VO_2$ polymorphs and vanadium-oxide stoichiometries.
- The potential enables large-scale thermal and mechanical simulations.

# Abstract

Vanadium dioxide is a technologically important thermochromic material with many applications. A deep machine learning interatomic potential was developed for $VO_2$ using density-functional-theory reference data spanning its thermochromic polymorphs $VO_2$ (R) and $VO_2$ (M1), non-thermochromic polymorphs $VO_2$ (A) and $VO_2$ (B), other stoichiometries including $V_2O_3$, $V_3O_5$, $V_3O_7$ and $V_2O_5$, scaled bulk cells, vacancy-containing configurations, low-index surfaces, and finite-temperature environments. The reference calculations employed DFT+U with the effective Hubbard $U$ parameter applied on V 3d states, while the configurational space was progressively expanded through concurrent-learning over 300–1200 K. For example, independent phase- and temperature-resolved tests yielded energy RMSE values of 2.70–4.93 meV/atom and force RMSE values of 0.144–0.233 eV/Å for $VO_2$ (R) and (M1), as well as reasonably reproduced lattice parameters, linear thermal expansion coefficients and partial radial distribution functions. Stress–strain simulations performed along all three Cartesian directions yield Young’s moduli of approximately 141 GPa for $VO_2$ (R) and 130 GPa for $VO_2$ (M1). Overall, the developed potential provides an accurate and computationally efficient description of the energetic, structural, thermal, and mechanical behavior of the principal $VO_2$ phases, while calculations for additional $VO_2$ polymorphs and $VO_x$ stoichiometries provide broader structural assessments beyond the primary R/M1 validation set.

# 1. Introduction

Vanadium dioxide ($VO_2$) is a prototypical transition-metal oxide that undergoes a reversible metal–insulator transition (MIT) near 340 K, accompanied by a structural transformation from the low-temperature monoclinic M1 phase to the high-temperature rutile R phase[1–3]. This transition produces pronounced changes in electrical conductivity and optical response, making $VO_2$ attractive for applications such as thermochromic smart windows, optical switches, and adaptive thermal-control devices [4–6]. The phase behavior of $VO_2$ originates from the strong coupling between lattice distortion, V–V pairing, changes in the local V–O bonding environment, and electron correlation, making its atomistic description particularly challenging. Strain, point defects, and surfaces can further modify the local short-range order and phase stability of $VO_2$ [7,8]. The coexistence of several competing structural motifs also means that a reliable atomistic model must remain accurate beyond equilibrium configurations. This requirement is especially important when finite-temperature simulations are used to explore structural fluctuations and phase-dependent behavior [9–11].

Density functional theory (DFT) provides a reliable first-principles framework for investigating the structural and energetic properties of $VO_2$. However, the localized V 3d electrons require an appropriate treatment of on-site electronic interactions, for which DFT+U is commonly employed [12–14]. Despite its accuracy, the high computational cost of DFT re-stricts accessible system sizes and simulation times, particularly for finite-temperature molecular dynamics, defect evolution, thermal expansion, and large-scale mechanical simulations. Machine-learning interatomic potentials (MLIPs) trained to describe a specific set of elements or even specific stoichiometry provide an efficient alternative by learning the potential-energy surface from first-principles energies, forces, and virial information. Once trained, these potentials can approach DFT accuracy while enabling molecular-dynamics simulations at substantially larger spatial and temporal scales (larger not only compared to DFT but also compared to universal MLIPs spanning all elements). Among available MLIP approaches, the Deep Potential framework represents the total energy as a sum of local atomic contributions described by symmetry-preserving neural-network descriptors[15–19]. This formulation allows complex many-body interactions to be represented while maintaining translational, rotational, and permutational invariance. The resulting computational efficiency makes Deep Potential models particularly suitable for examining temperature-dependent structural evolution and mechanical response in complex oxide systems.

The reliability of a machine-learning potential strongly depends on the diversity of its training database. Concurrent-learning approaches, such as DP-GEN, improve configurational sampling through iterative cycles of model training, molecular-dynamics exploration, uncertainty estimation, and DFT labeling of informative structures [20–23]. This strategy reduces unnecessary first-principles calculations while progressively extending the domain over which the potential remains reliable. Such approaches have recently demonstrated considerable potential for large-scale simulations of structurally complex transition-metal oxides [21,24–26]. Equally importantly, active learning provides a systematic way to identify configurations for which the current potential is insufficiently accurate and to incorporate them into subsequent training cycles. Validation of a Deep Potential model requires more than reproducing equilibrium lattice constants. Energy parity analysis measures how accurately the learned potential reproduces the DFT energy landscape, whereas force parity directly assesses the quantities governing atomic motion. Thermal expansion provides a test of the finite-temperature anharmonic response, while radial distribution functions (RDFs) evaluate whether the characteristic V–O, V–V, and O–O coordination environments are retained during molecular dynamics [18,27–29].

In this work, a Deep Potential model for $VO_2$ is developed using PBE+U reference calculations combined with concurrent learning. The configurational training set includes rutile and monoclinic $VO_2$, strained bulk structures, V and O vacancy configurations, surfaces, and thermally sampled structures between 300 and 1200 K. The resulting potential is evaluated using DFT–DeepMD energy and force parity tests, equilibrium lattice parameters, cohesive energies, temperature-dependent thermal expansion coefficients, and partial RDFs. Its mechanical response is further examined through stress–strain simulations and phase-dependent Young’s moduli for R and M1 $VO_2$. Together, these complementary benchmarks assess the accuracy of the learned potential-energy surface and its ability to reproduce structural, thermal, and mechanical behavior, providing a basis for large-scale atomistic simulations of $VO_2$.

# 2. Computational Methodology

## 2.1 Density-functional-theory calculations

The reference energies, atomic forces, and structural data used for training and validation were obtained from density functional theory calculations within the plane-wave projector augmented-wave (PAW) formalism. Exchange-correlation effects were treated using the Perdew-Burke-Ernzerhof (PBE) generalized-gradient approximation [30–32]. A plane-wave kinetic-energy cutoff of 400 eV was adopted for all reference calculations so that the energetic and force labels entering the machine-learning database were generated at a consistent numerical level.

Brillouin-zone sampling was selected according to the simulation-cell dimensions. For the $3 \times 2$ surface supercells with (001), (110), and (111) crystallographic orientations, a $5 \times 5 \times 1$ Monkhorst–Pack k-point mesh was employed. Electronic self-consistency was converged to $10^{-6}$ eV, while ionic relaxations were continued until the magnitude of the residual force on each atom was below 0.01 eV/Å.

Because the electronic structure of $VO_2$ is strongly influenced by localized V 3d states, the calculations employed the Dudarev DFT+U formulation [13,33,34]. An effective Hubbard parameter $U_{\text{eff}} = 2.72$ eV [35] was applied to 3d orbitals of V, while no Hubbard correction was applied to O. The same DFT+U setup was retained for all labelled configurations in order to avoid mixing reference levels within the training database. Surface structures were cleaved from optimized bulk cells and separated by 18 Å of vacuum along the surface-normal direction to suppress interactions between periodically repeated slabs. Atomic positions were subsequently relaxed before those structures were used as references or as starting points for configurational sampling.

The purpose of the DFT calculations in the present workflow was not limited to reproducing equilibrium crystals. Instead, DFT was used as the labeling engine for a broad collection of distorted and finite-temperature configurations. Maintaining a single electronic-structure protocol across bulk, strained, defective, and surface environments is essential because the Deep Potential model learns relative energies and force patterns directly from these labels. Any systematic inconsistency in the reference calculations would therefore be inherited by the fitted potential.

## 2.2 Deep Potential model architecture

The machine-learning interatomic potential was constructed using the Deep Potential (DP) framework, as implemented in the DeePMD-kit software[15,16]. In this formalism, the total energy of a configuration is written as the sum of atomic energy contributions, with each contribution determined by the local environment surrounding a given atom. This local decomposition makes the model size-extensive and enables the same trained potential to be applied to simulation cells much larger than those used for the underlying DFT calculations. Local environments were transformed into symmetry-preserving descriptors before being supplied to the neural network.

The embedding network contained three hidden layers with 16, 32, and 64 neurons, respectively, and the fitting network consisted of three fully connected layers with 160 neurons in each layer. Neighbor information was included within a cutoff radius of 6.0 Å, together with a smooth switching function near the cutoff boundary to maintain continuous energies and forces. The network was optimized against DFT energies, atomic forces, and virial information. Energy labels constrain the global shape of the potential-energy surface, force labels provide local derivative information, and virial labels constrain the response to cell deformation.

## 2.3 Training database construction

The initial training database consisted of 2000 configurations representing structurally distinct $VO_2$ environments rather than relying exclusively on equilibrium configurations. For both the rutile and M1 phases, the database incorporated equilibrium bulk structures together with uniformly scaled cells corresponding to reduced and expanded lattice parameters. These configurations expose the model to local environments on both sides of the equilibrium volume and therefore improve its ability to interpolate under thermal expansion or compression. Additional distorted structures were generated by introducing small atomic displacements and modest lattice perturbations. Point-defect configurations containing one or two V vacancies and one or two O vacancies were introduced in 48-atom supercells to broaden the local coordination environments beyond the stoichiometric bulk lattice. For each phase, surface slabs were constructed independently using the (001), (110), and (111) planes defined in the corresponding rutile or monoclinic M1 crystallographic cell.

These structures introduce under-coordinated atoms and bonding motifs that do not occur in the bulk phases and therefore provide an important test of whether the model can distinguish between chemically and geometrically different local environments. Finite-temperature configurations were obtained from molecular-dynamics exploration so that anharmonic displacements and thermally broadened coordination shells were represented in the labelled data[36]. The later stages of the sampling strategy extended the explored space to additional vanadium-oxide and $VO_2$ polymorph configurations, including $V_2O_3$, $V_2O_5$, $V_3O_5$, $V_3O_7$, $VO_2$ (B), and $VO_2$ (A). These additions should be interpreted as an effort to broaden chemical and structural exposure rather than as proof that the resulting model has been exhaustively validated for every listed compound. The strongest validation in the present manuscript remains the R and M1 $VO_2$ domain, for which phase- and temperature-resolved parity and RDF comparisons are available.

## 2.4 Concurrent-learning and configurational-exploration strategy

Configurational sampling was progressively expanded through a DP-GEN-style concurrent-learning strategy [20,37]. In each cycle, an ensemble of Deep Potential models with the same architecture but different initial parameters were trained on the current labelled database. The ensemble was then used to perform molecular-dynamics exploration. Configurations sampled during exploration were assessed through model disagreement, particularly the spread in predicted atomic forces. Low-deviation structures were considered to lie inside an already well-represented region of the potential-energy surface, while configurations with intermediate disagreement were treated as informative candidates for new DFT labeling. Very large deviations were interpreted as regions in which the current models were not yet reliable enough for direct physical interpretation. The exploration schedule was deliberately organized from relatively simple bulk configurations toward more complex environments. For rutile $VO_2$, the first cycles sampled scaled bulk structures under NVT conditions at 300-1200 K, followed by vacancy-containing structures and the three low-index surfaces. NPT bulk exploration was then introduced at 300, 800, and 1200 K to allow the simulation cell to respond to temperature and pressure. The same procedure was then applied for the monoclinic phase. Final iterations broadened the sampled chemical space to neighboring vanadium oxides and additional $VO_2$ polymorphs. Table 1 summarizes the supplied iteration schedule. This staged approach reduces the probability that early models are immediately exposed to highly complex environments before the basic bulk energy landscape has been learned.

**Table 1.** DP-GEN iteration strategy used to explore the configurational space. Bulk_095, Bulk_100, and Bulk_105 denote bulk cells obtained by applying scale factors of 0.95, 1.00, and 1.05, respectively, to the reference cell vectors. Vac_1O/Vac_2O and Vac_1V/Vac_2V denote one/two O or V vacancies per simulation supercell, respectively. Surf_hkl denotes a slab with Miller indices (hkl) defined in the crystallographic basis of the corresponding phase. The schedule progresses from scaled bulk $VO_2$ (R) and $VO_2$ (M1) structures to vacancy and surface configurations, followed by NPT bulk exploration and additional vanadium-oxide/$VO_2$-polymorph configurations. The NPT pressure conditions were employed only during configurational exploration to broaden the sampled potential-energy surface

| Iteration | Structures | Ensemble | MD steps | Temperature (K) |
| --- | --- | --- | --- | --- |
| Rutile $VO_2$ (R) exploration block | | | | |
| 1 | Bulk_095, Bulk_100, Bulk_105 | NVT | 2000 | 300 |
| 2 | Bulk_095, Bulk_100, Bulk_105 | NVT | 4000 | 300, 800 |
| 3 | Bulk_095, Bulk_100, Bulk_105 | NVT | 8000 | 800, 1200 |
| 4 | Vac_1O, Vac_1V, Vac_2O, Vac_2V | NVT | 4000 | 300, 800 |
| 5 | Vac_1O, Vac_1V, Vac_2O, Vac_2V | NVT | 8000 | 800, 1200 |
| 6 | Surf_001, Surf_110, Surf_111 | NVT | 4000 | 300, 800 |
| 7 | Surf_001, Surf_110, Surf_111 | NVT | 8000 | 800, 1200 |
| 8 | Bulk_100 | NPT | 2000 | 300 |
| 9 | Bulk_100 | NPT | 4000 | 800 |
| 10 | Bulk_100 | NPT | 8000 | 1200 |
| Monoclinic $VO_2$ (M1) exploration block | | | | |
| 11 | Bulk_095, Bulk_100, Bulk_105 | NVT | 2000 | 300 |
| 12 | Bulk_095, Bulk_100, Bulk_105 | NVT | 4000 | 300, 800 |
| 13 | Bulk_095, Bulk_100, Bulk_105 | NVT | 8000 | 800, 1200 |
| 14 | Vac_1O, Vac_1V, Vac_2O, Vac_2V | NVT | 4000 | 300, 800 |
| 15 | Vac_1O, Vac_1V, Vac_2O, Vac_2V | NVT | 8000 | 800, 1200 |
| 16 | Surf_001, Surf_110, Surf_111 | NVT | 4000 | 300, 800 |
| 17 | Surf_001, Surf_110, Surf_111 | NVT | 8000 | 800, 1200 |
| 18 | Bulk_100 | NPT | 2000 | 300 |
| 19 | Bulk_100 | NPT | 4000 | 800 |
| 20 | Bulk_100 | NPT | 8000 | 1200 |
| Exploration of additional polymorphs and stoichiometries | | | | |
| 21 | $V_2O_3$ | NVT | 4000 | 800 |
| 22 | $V_2O_5$ | NVT | 4000 | 800 |
| 23 | $V_3O_5$ | NVT | 4000 | 800 |
| 24 | $V_3O_7$ | NVT | 2000 | 800 |
| 25 | $VO_2$ (B) | NVT | 2000 | 800 |
| 26 | $VO_2$ (A) | NVT | 2000 | 800 |

## 2.5 Molecular-dynamics simulations and property evaluation

Molecular dynamics (MD) simulations were performed using the Large-scale Atomic/Molecular Massively Parallel Simulator (LAMMPS) [38,39] to validate the reliability of developed DeepMD potential by calculating the structural, thermal, mechanical parameters and partial O–O, V–O, and V–V radial distribution functions of vanadium oxides spanning different polymorphs of $VO_2$ including $VO_2$ (R), $VO_2$ (M1), $VO_2$ (B) and $VO_2$ (A) as well other stoichiometries such as $V_2O_3$ and $V_2O_5$. The first part of validation was studying the structural parameters in terms of calculating lattice parameters and cohesive energy. For this purpose, the simulations were performed in the framework of the molecular static method that means all structures were relaxed and optimized at temperature was set in 0 K.

The second part focused on calculating the linear expansion coefficient as important parameter to study the thermal properties. Recall that the calculated linear expansion coefficient was averaged in the three directions due to anisotropy of all these structures. Initially, energy of the system was minimized to obtain an equilibrium structure (same strategy of calculating structural parameters) and then the thermal expansion process was carried out with an isobaric-isothermal NPT ensemble (Nose-Hoover thermostat). The trajectory of atoms (positions and velocities) was determined using the Verlet algorithm with a time step of 0.001 ps as well the thermostat and barostat damping time was 0.01 and 1.0, respectively. The temperature range used was from 300 to 800 K, more specifically 100 to 300 K (below the transition temperature of 68 °C) with a step of 25 K for $VO_2$ (M1) and 300 to 800 K (above 68 °C) with a step of 50 K for $VO_2$ (R). At each temperature step, the structure was annealed for 50 ps. In this part of study, the sizes of simulation supercells representing individual structures were as following: VO2 (R) containing 2160 atoms consisted of 6 × 6 × 10 unit cells, $VO_2$ (M1) containing 2160 atoms consisted of 6 × 5 × 6 unit cells, $VO_2$ (B) containing 1728 atoms consisted of 2 × 6 × 6 unit cells, $VO_2$ (A) containing 1536 atoms consisted of 4 × 4 × 4 unit cells, $V_2O_3$ containing 2160 atoms consisted of 6 × 6 × 2 unit cells) and $V_2O_5$ containing 2688 atoms consisted of 8 × 3 × 8 unit cells. Periodic boundary conditions were applied in all directions to mimic bulk properties.

The last part in this validation was studying the mechanical properties through applying a strain-rate of $10^{10}$ $s^{-1}$ at 300 K of bulk system of $VO_2$ (R) and $VO_2$ (M1), and Young’s modulus was obtained from the initial linear elastic region of the stress–strain response. The supercell of $VO_2$ (R) was 6 × 6 × 10 unit with 2160 atoms and that of $VO_2$ (M1) was 7 × 8 × 8 with 5376 atoms as shown in Figure 1. For parity analysis, DeepMD energies and Cartesian force components were compared with independent DFT reference configurations for both R and M1 $VO_2$, and agreement was quantified using root mean squared error (RMSE) and coefficient of determination ($r^2$). Mechanical behavior was evaluated from the stress–strain response of bulk R and M1 $VO_2$, and Young’s modulus was obtained from the initial linear elastic region of each curve.

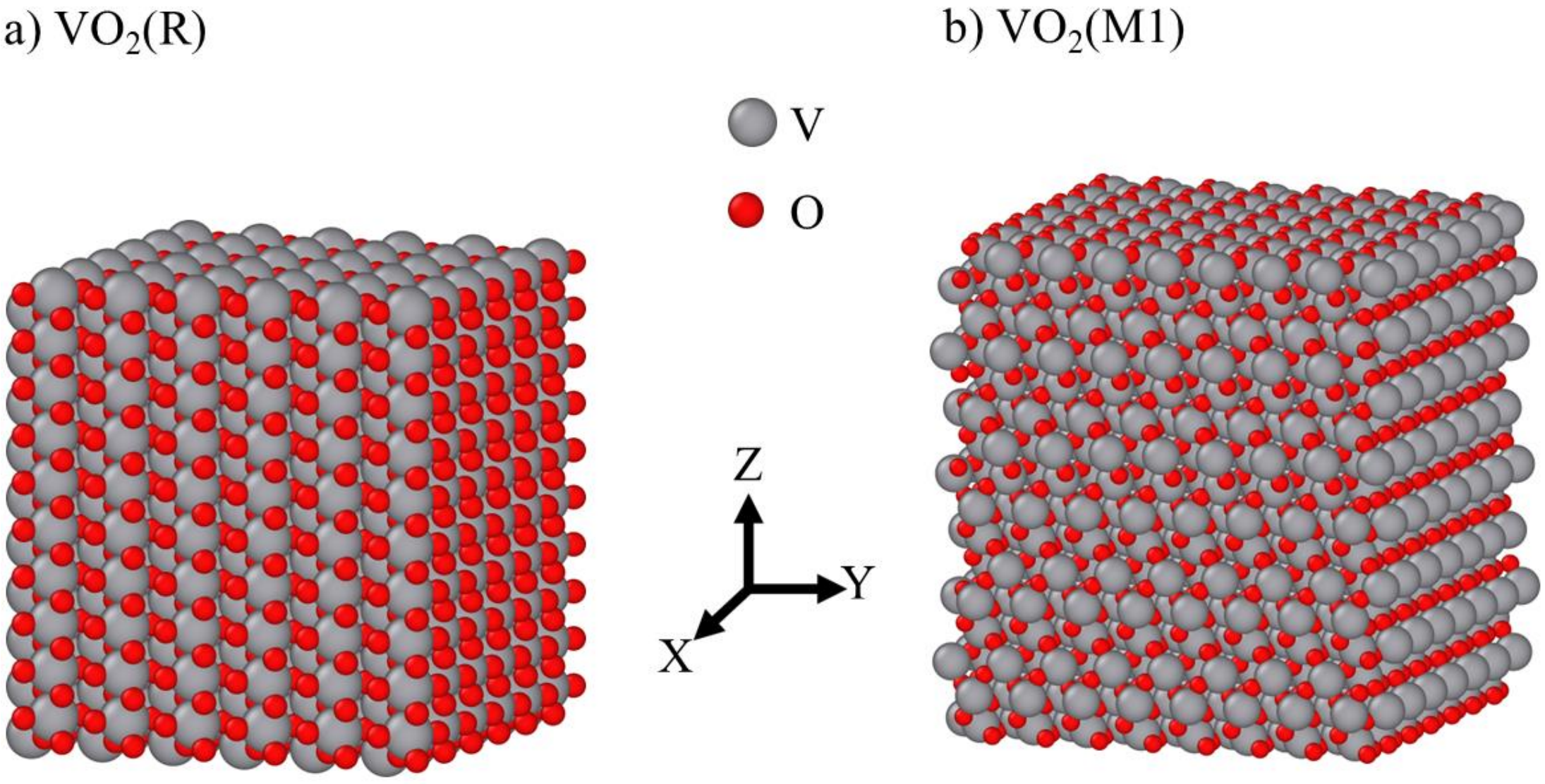

**Figure 1.** Bulk supercells of the main vanadium dioxide ($VO_2$) phases considered in this study: (a) $VO_2$ (R) representing the rutile phase and (b) $VO_2$ (M1) representing the monoclinic M1 phase. Vanadium (V) and oxygen (O) are shown as gray and red spheres, respectively.

## 3. Results and Discussion

### 3.1 Phase- and temperature-resolved energy accuracy

The energetic fidelity of the potential was first evaluated using independent DFT-labelled configurations of rutile and monoclinic M1 $VO_2$ at 300, 800, and 1200 K. Periodic simulation cells constrained each polymorph to its respective crystal topology, allowing the metastable continuation of both phases to be sampled above the experimental thermochromic transition temperature of approximately 341 K. Figure 2 shows the corresponding energy parity plots on a per-atom basis. The R- and M1-derived cells were propagated within their respective periodic simulation cells, so these tests assess the model accuracy within each structural basin rather than the equilibrium thermodynamic stability of a phase at the stated temperature. In all six datasets, the points remain closely distributed around the ideal $y = x$ line. For $VO_2$ (R), the energy RMSE values are 2.91, 2.96, and 4.93 meV/atom at 300, 800, and 1200 K, with $r^2$ values of 0.991, 0.987, and 0.987, respectively. For $VO_2$ (M1), the corresponding RMSE values are 3.92, 3.52, and 2.70 meV/atom, with $r^2$ values of 0.929, 0.963, and 0.970. Thus, both phases retain errors of only a few meV/atom across the investigated configuration sets despite the lower symmetry of $VO_2$ (M1). The non-monotonic variation of the errors with temperature indicates that predictive accuracy depends on the specific configurational coverage of the training and test sets rather than on temperature alone.

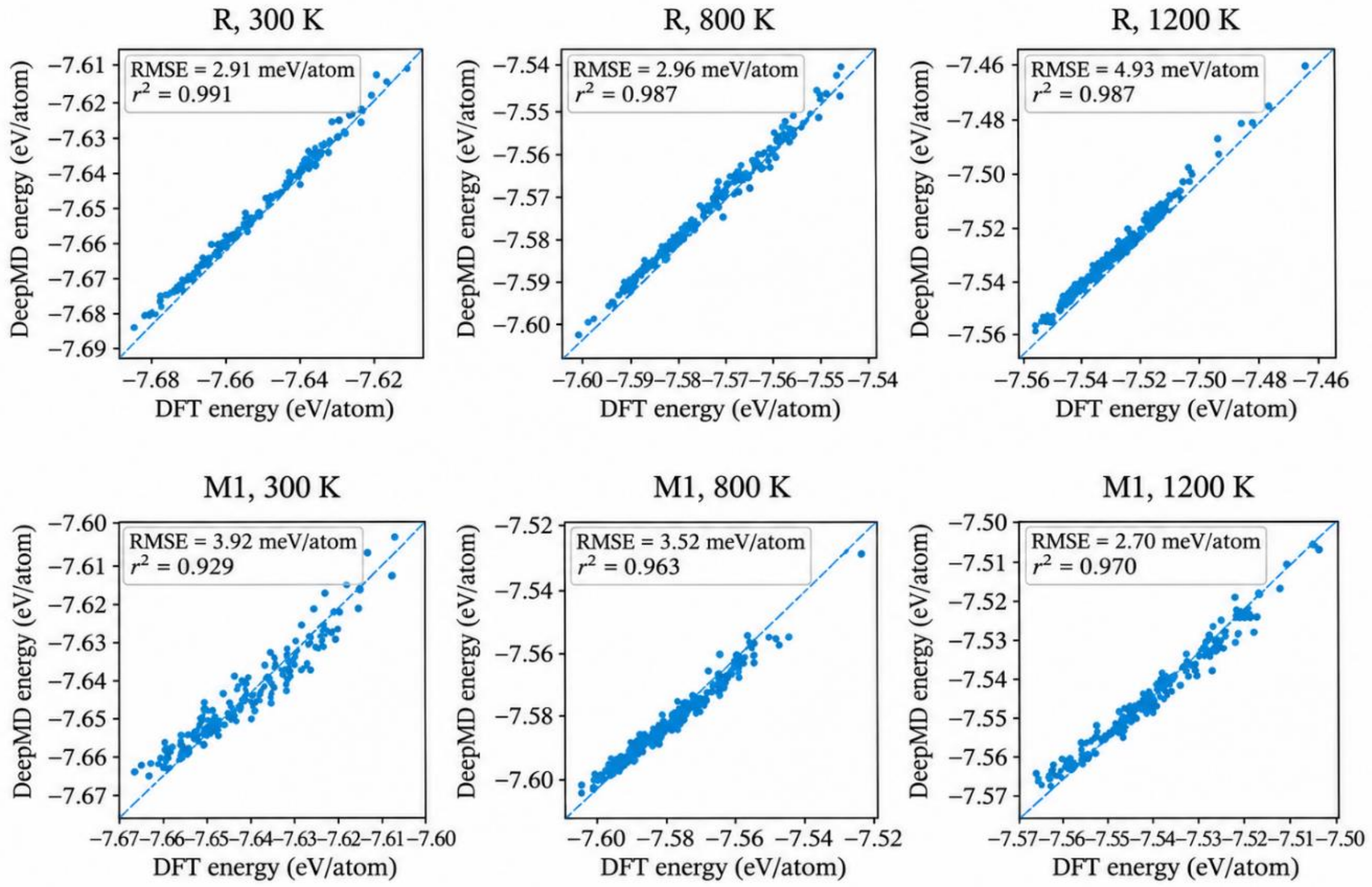

**Figure 2.** Parity plots comparing DFT reference energies with DeepMD-predicted energies for rutile (R) and monoclinic (M1) $VO_2$ configurations at 300, 800, and 1200 K. The dashed diagonal line denotes perfect agreement ($y = x$). RMSE and $r^2$ values are reported in each panel. The close clustering of the data around the parity line demonstrates that the model reproduces the DFT energy landscape across both principal phases and over the investigated temperature range.

## 3.2 Atomic-force accuracy

Because molecular-dynamics trajectories are propagated from atomic forces, force accuracy provides a stringent validation of the learned potential. Figure 3 compares the individual Cartesian force components predicted by DeepMD with the DFT references. The much wider force ranges sampled at 800 and 1200 K test the response of the potential away from equilibrium, where local environments are more strongly distorted and the model is required to reproduce steeper regions of the potential-energy surface. For rutile $VO_2$, the force RMSE values are 0.151 eV/Å at 300 K, 0.228 eV/Å at 800 K, and 0.233 eV/Å at 1200 K, with $r^2$ values between 0.950 and 0.973. The increase in RMSE with temperature is consistent with the broader force distribution at elevated temperature. For the M1 phase, the corresponding RMSE values are 0.144, 0.194, and 0.213 eV/Å, and the $r^2$ values remain between 0.965 and 0.974. These results show that the force predictions remain strongly correlated with DFT across both phases, although the absolute scatter is visibly larger than in the energy parity plots. The remaining force deviations may contribute to differences in RDF peak widths and intensities. The strong force correlations obtained across both phases and temperatures support the use of the potential for the structural and finite-temperature simulations considered here.

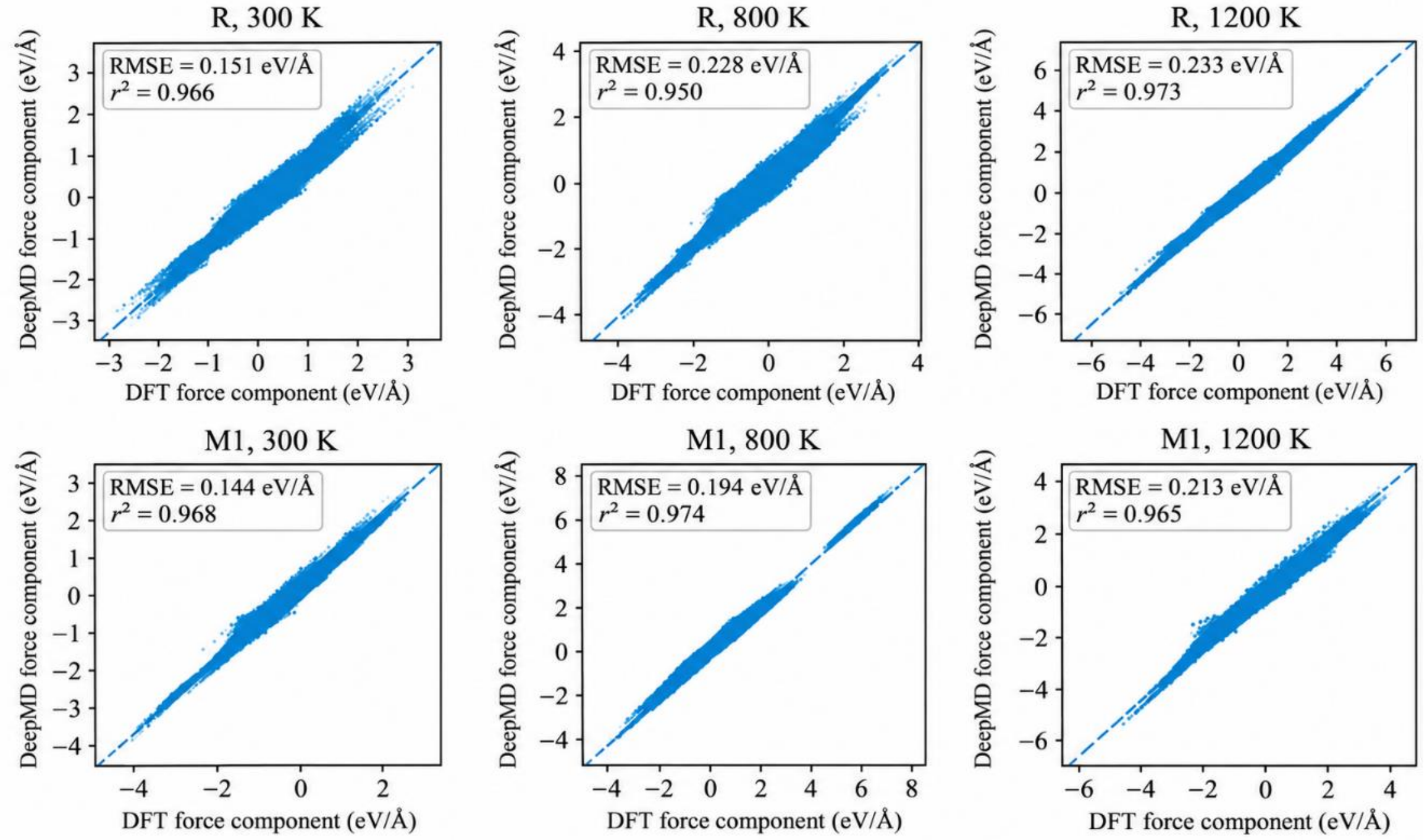

**Figure 3.** Parity plots comparing DFT reference atomic-force components with DeepMD predictions for $VO_2$ (R) and $VO_2$ (M1) at 300, 800, and 1200 K. Each point represents one Cartesian force component, and the dashed line indicates perfect agreement ((y=x)). The corresponding RMSE and ($r^2$) values are given in each panel.

### 3.3 Equilibrium structures and cohesive-energy trends

The equilibrium lattice parameters provide a direct test of whether the learned potential locates physically meaningful structural minima. Table 2 summarizes the lattice constants and cohesive energies obtained with the DeepMD potential for several $VO_2$ polymorphs as well as $V_2O_3$ and $V_2O_5$. For rutile $VO_2$, the predicted $a = b = 4.518$ Å and $c = 2.830$ Å agree well with experimental values of approximately 4.55 and 2.86–2.88 Å, respectively[40]. The deviations are below ≈2%, indicating that the potential reproduces the basic tetragonal lattice geometry of the rutile phase. For monoclinic M1 $VO_2$, the calculated values are $a = 5.534$, $b=4.353$ Å, $c=5.179$ Å and $\beta = 117.3°$ compared with experimental values of approximately 5.38, 4.52, 5.75 Å, and $\beta = 122.6°$ respectively [40]. The $a$ and $b$ lattice parameters are reproduced reasonably well, whereas the $c$ parameter is underestimated relative to its experimental value, indicating a larger deviation along this crystallographic direction. The $VO_2$ (B) and $VO_2$ (A) provide additional structural assessments. The $VO_2$ (A) phase shows very close agreement with the reported lattice parameters, whereas $VO_2$ (B) exhibits somewhat larger deviations. The $V_2O_3$ and $V_2O_5$ calculations further examine the behavior of the potential outside stoichiometric $VO_2$, with varying degrees of agreement with literature structural data[40]. The cohesive energies reported in Table 2 provide an additional measure of structural binding.

**Table 2.** Lattice parameters and cohesive energies ($E_{coh}$) predicted by the DeepMD potential for $VO_2$ polymorphs and selected vanadium oxides. Literature values are shown in parentheses. The additional vanadium-oxide systems provide broader structural assessments beyond the primary R/M1 validation set [40–44].

| Phase | Crystal structure | $a$ (Å) | $b$ (Å) | $c$ (Å) | Z | $E_{coh}$ (eV/atom) |
|---|---|---|---|---|---|---|
| $VO_2$ (R) | Tetragonal ($P4_2/mnm$) | 4.518 (4.55) | 4.518 (4.55) | 2.830 (2.88) | 2 | -8.649 |
| $VO_2$ (M1) | Monoclinic ($P2_1/c$) | 5.534 (5.38) | 4.353 (4.52) | 5.179 (5.75) | 4 | -8.494 |
| $VO_2$ (B) | Monoclinic (C2/m) | 13.412 (12.03) | 4.117 (3.69) | 6.859 (6.42) | 8 | -7.975 |
| $VO_2$ (A) | Tetragonal ($P4_2/ncm$) | 8.429 (8.43) | 8.429 (8.43) | 7.679 (7.68) | 16 | -5.951 |
| $V_2O_3$ | Rhombohedral | 4.837 (4.953) | 4.189 (4.953) | 13.717 (13.994) | 6 | -8.850 |
| $V_2O_5$ | Orthorhombic (Pmmn) | 3.546 (3.564) | 11.453 (11.512) | 4.349 (4.368) | 1 | -8.403 |

### 3.4 Temperature-dependent lattice response

Thermal expansion provides a finite-temperature validation that is complementary to static lattice optimization. A model can reproduce an equilibrium lattice constant while still giving an incorrect anharmonic response, so the temperature dependence of the cell dimensions is an important test of the shape of the learned potential-energy surface around the equilibrium structure. Table 3 lists the mean linear thermal-expansion coefficients, averaged over both the investigated temperature intervals and the three simulation-cell directions for each phase and composition.

For rutile $VO_2$, the predicted average linear expansion coefficient between 300 and 800 K is $12.00 \times 10^{-6}$ $K^{-1}$. The experimental value is $13.35 \times 10^{-6}$ $K^{-1}$ [45], revealing an underestimation of roughly 10%. Considering that this property depends on anharmonic sampling over a broad temperature interval, the agreement is encouraging and supports the use of the potential for the average high-temperature lattice response of the rutile phase. The result is also consistent with the well reproduced rutile lattice constants and the strong R-phase energy/force parity observed above. For $VO_2$ (M1), the calculated average linear thermal-expansion coefficient is $11.87 \times 10^{-6}$ $K^{-1}$ over 100–300 K and increases to $12.99 \times 10^{-6}$ $K^{-1}$ over 200–340 K. The commonly cited experimental average for the monoclinic phase is approximately $5.70 \times 10^{-6}$ $K^{-1}$ near room temperature [42,45], although experimentally reported thermal-expansion behavior is strongly temperature- and direction-dependent. The increase in the calculated coefficient on approaching the transition temperature is physically reasonable, since the thermal-expansion coefficient is expected to increase with temperature in this regime. Accordingly, the calculated M1 values are higher than the reported average experimental value, but the comparison should be interpreted in view of the pronounced anisotropy and temperature dependence of $VO_2$ thermal expansion.

The additional phases exhibit a broader range of thermal-expansion behavior. $VO_2$ (B) shows positive expansion coefficients across all investigated temperature intervals, whereas the $VO_2$ (A) phase displays pronounced sign changes, including strongly negative values [46] over the 200–340 K and 300–800 K ranges (approximately up to the temperature at which these two polymorphs convert to $VO_2$ (R)). These large negative coefficients suggest a highly non-linear thermal response and should therefore be interpreted cautiously rather than as conventional linear thermal expansion. The $V_2O_3$ and $V_2O_5$ results likewise indicate that the potential captures qualitatively different thermal responses across vanadium-oxide compositions.

**Table 3.** Average linear thermal-expansion coefficients $\alpha_L$ ($\times 10^{-6}$ $K^{-1}$) predicted by DeepMD. Available experimental values are shown beneath the corresponding predictions [45].

| Phase | Crystal structure | 100-300 K | 200-340 K | 300-800 K |
| --- | --- | --- | --- | --- |
| $VO_2$ (R) | Tetragonal<br>($P4_2/mnm$) | - | - | 12.00<br>(13.35) |
| $VO_2$ (M1) | Monoclinic<br>($P2_1/c$) | 11.87<br>(5.70) | 12.99 | - |
| $VO_2$ (B) | Monoclinic<br>(C2/m) | 8.09 | 12.68 | 11.51 |
| $VO_2$ (A) | Tetragonal<br>($P4_2/ncm$) | 34.61 | -117.17 | -26.77 |
| $V_2O_3$ | Rhombohedral | 11.00 | 19.47 | 17.19 |
| $V_2O_5$ | Orthorhombic<br>(Pmmn) | 25.30 | 13.35 | 8.08 |

### 3.5 Local structural validation from radial distribution functions

The energy and force parity plots quantify agreement with DFT labels, but they do not by themselves show whether the resulting molecular-dynamics trajectories preserve the correct local coordination. Partial radial distribution functions provide this complementary structural test by measuring the probability of finding selected atom pairs at a given separation. Figure 4 compares the O-O, V-O, and V-V RDFs obtained from DeepMD and DFT trajectories for both M1 and rutile $VO_2$. For both phases, the principal V-O first-shell peak occurs at nearly the same position in the DeepMD and DFT curves, showing that the local vanadium-oxygen coordination environment is retained. The O-O distributions likewise exhibit broadly consistent first-shell and medium-range peak positions. Agreement in peak position is especially important because it reflects the equilibrium distances preferred by the learned potential during finite-temperature dynamics. The similarity of these dominant coordination features is therefore consistent with the lattice-parameter results and with the strong correlation observed in the energy and force parity plots. The V-V distributions provide a more sensitive probe of phase-dependent cation ordering. The DeepMD trajectories reproduce the main V-V coordination features of both R and M1, albeit the detailed peak heights, widths, and splitting are not identical to the DFT reference. The differences are most noticeable for higher-order shells and for the monoclinic phase, where local V-V environments are present. Such deviations are expected to be more sensitive to small force errors and to the finite length of the trajectories used for statistical averaging. Overall, the RDF analysis indicates that the potential reproduces the dominant short- and medium-range structural motifs while leaving room for improvement in the detailed probability distribution of selected coordination shells.

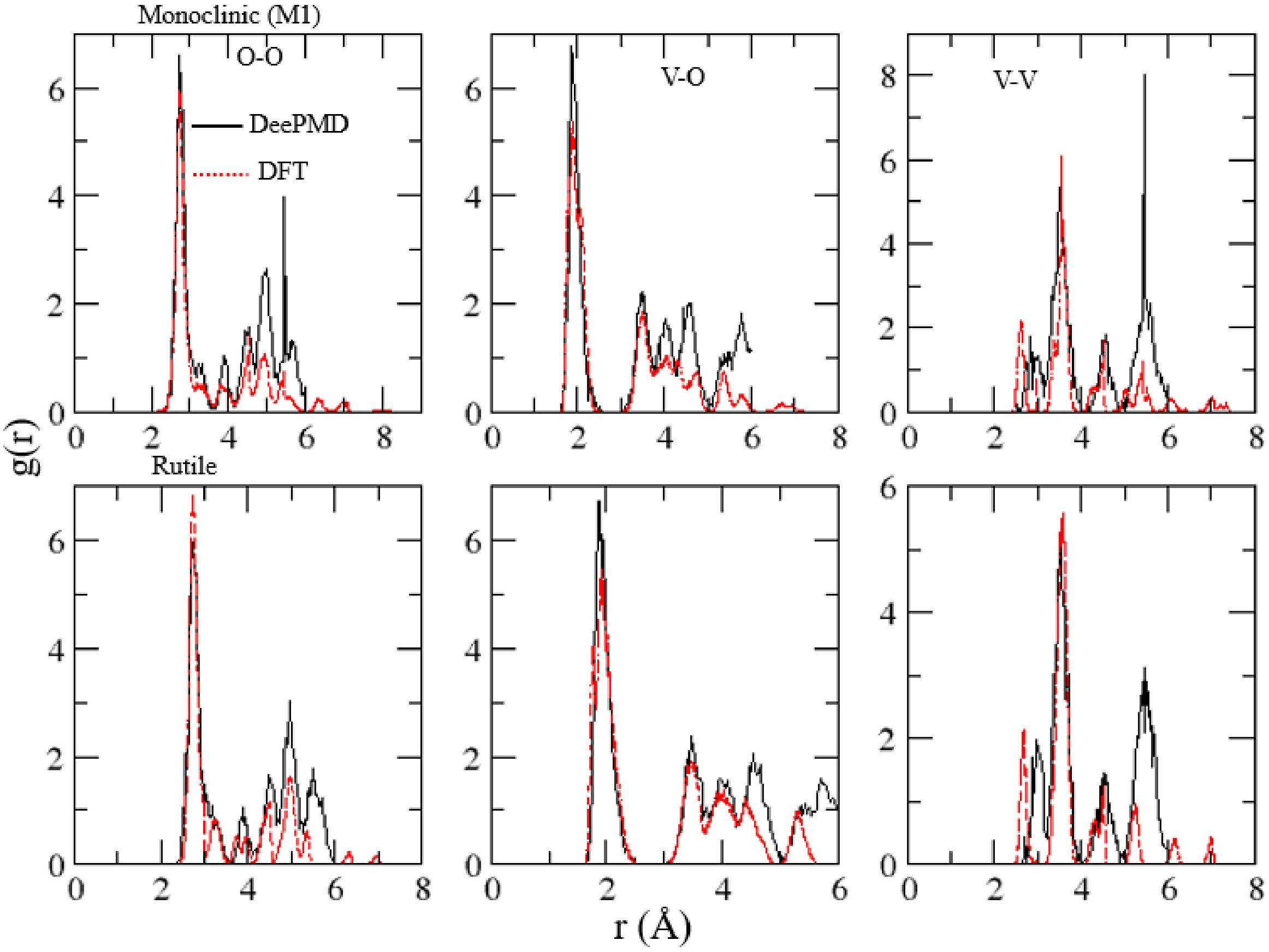

**Figure 4.** Comparison of partial radial distribution functions obtained from DeepMD molecular dynamics (solid black) and DFT calculations (Born-Oppenheimer MD; dashed red) for monoclinic M1 (upper row) and rutile R (lower row) $VO_2$. The columns correspond to O-O, V-O, and V-V pair correlations. The principal peak positions are broadly reproduced, whereas increasingly higher-order shells show increasing differences in peak intensity, splitting, and broadening.

### 3.6 Mechanical response and Young’s modulus

The mechanical response of the two principal $VO_2$ phases was examined using stress–strain simulations with the trained DeepMD potential. Figure 5 compares the calculated curves for rutile and monoclinic M1 $VO_2$. In both phases, the stress initially increases approximately linearly with strain, defining an elastic regime from which the Young’s modulus can be determined. The rutile phase develops the steeper initial response and reaches a maximum stress of about 9 GPa, whereas the M1 phase reaches approximately 5 GPa. Beyond these maxima, both curves show pronounced softening followed by a fluctuating stress response at larger strain, indicating that the deformation has entered a strongly nonlinear regime in which the initial elastic description is no longer applicable.

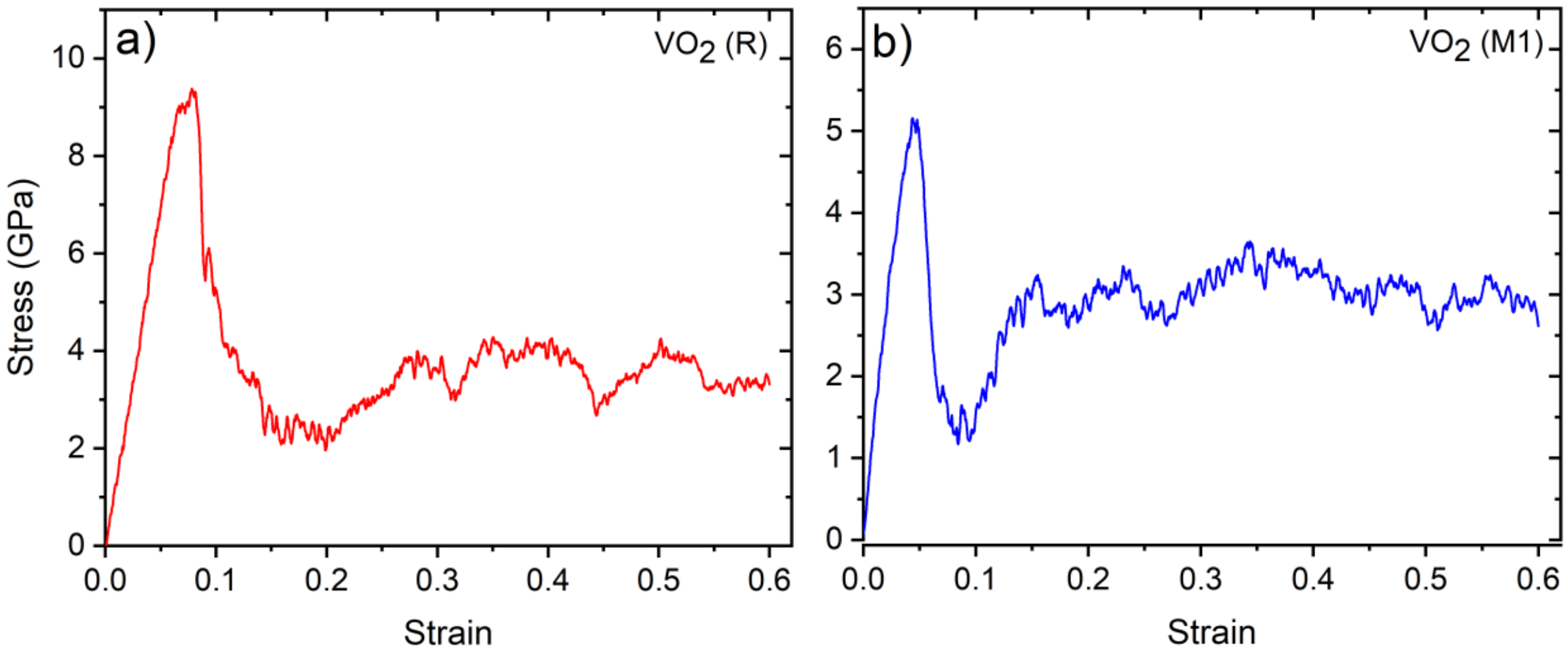

**Figure 5.** Stress–strain response predicted by the DeepMD potential for bulk $VO_2$: (a) rutile (R) and (b) monoclinic (M1) phases. Both phases exhibit an initial elastic region followed by a maximum stress and pronounced post-peak softening at larger strain.

The Young’s moduli extracted from the initial response are summarized in Table 4. $VO_2$(R) gives $E$ = 141 GPa, whereas $VO_2$(M1) gives $E$ = 130 GPa. Thus, within the present DeepMD simulations, the rutile phase is approximately 11 GPa stiffer than the monoclinic phase. The difference is consistent with the distinct local bonding and lattice symmetries sampled by the two phases and demonstrates that the potential produces a phase-sensitive mechanical response rather than a single generic stiffness. The larger maximum stress of $VO_2$ (R) shown in Figure 4 also indicates a greater resistance to the applied deformation within the specific loading protocol used for these simulations.

**Table 4.** Young’s modulus predicted from the DeepMD stress–strain response of rutile and monoclinic $VO_2$.

| Phase | Crystal structure | Young’s modulus, $E$ (GPa) |
| --- | --- | --- |
| $VO_2$ (R) | Tetragonal ($P4_2/mnm$) | 141 |
| $VO_2$ (M1) | Monoclinic ($P2_1/c$) | 130 |

These mechanical predictions extend the analysis beyond equilibrium and finite-temperature structural properties by examining the response of the learned potential under applied deformation. The DeepMD stress–strain curves provide direct insight into the elastic response of $VO_2$ and reveal a clear phase dependence in its mechanical behavior. Overall, the results demonstrate that the trained potential captures the deformation response of $VO_2$ within the investigated strain range.

## 3.7 Integrated assessment, applicability, and limitations

Taken together, the energy, force, structural, thermal, and mechanical results collectively define a clear domain of confidence for the present potential. The strongest validation is obtained for rutile and monoclinic M1 $VO_2$, which are explicitly sampled throughout the concurrent-learning workflow and evaluated against phase- and temperature-resolved DFT energies and forces. Within this domain, the model reproduces energies with errors of only a few meV/atom, maintains strong force correlations over 300–1200 K, preserves the principal RDF peak positions, and shows particularly good agreement for the rutile lattice parameters and its 300–800 K thermal expansion. The predicted Young’s moduli further reveal a distinct phase-dependent mechanical response between the R and M1 phases. The additional $VO_2$ (B), $VO_2$ (A), $V_2O_3$, and $V_2O_5$ calculations provide broader structural and thermal assessments beyond the principal R/M1 validation set. Their varying levels of agreement indicate that quantitative confidence is highest for the R/M1 domain. Overall, the combined results demonstrate that the developed DeepMD potential provides a reliable description of the structural, thermal, and mechanical behavior of $VO_2$ within the investigated configurational range. The potential file, tested using LAMMPS (29 August 2024) with the DeePMD-kit 3.1.0 LAMMPS plugin (CUDA build), is freely available for all practitioners in this field as a part of the electronic dataset.

## 4. Conclusions

A Deep Potential interatomic model for technologically important $VO_2$ has been developed from a PBE+U reference database and refined through a staged concurrent-learning strategy. The configurational exploration covers the R and M1 phases, scaled bulk cells, V and O vacancy structures, low-index surfaces, NVT and NPT sampling over 300–1200 K, and later-stage exploration of additional $VO_2$ polymorphs and vanadium oxides. Independent tests demonstrate strong energetic accuracy across the two principal phases, with energy RMSE values of 2.70–4.93 meV/atom and force RMSE values of 0.144–0.233 eV/Å. The rutile lattice parameters are reproduced within approximately 2% of the cited experimental values, and its calculated thermal-expansion coefficient of $12.00 \times 10^{-6}$ $K^{-1}$ between 300 and 800 K is close to the experimental value of $13.35 \times 10^{-6}$ $K^{-1}$. Partial RDFs show that the dominant O–O, V–O, and V–V coordination features are retained for both R and M1.

The stress–strain calculations additionally predict direction-averaged Young’s moduli of 141 GPa for $VO_2$ (R) and 130 GPa for $VO_2$ (M1), obtained by averaging the values calculated along the three simulation-cell directions, demonstrating a clear phase dependence of the mechanical response. Overall, the combined energetic, structural, thermal, and mechanical results demonstrate that the developed DeepMD potential provides a reliable and computationally efficient description of $VO_2$ within the validated R/M1 configurational domain, while the additional polymorphs provide broader assessments of model behavior outside the primary validation set. The potential file is freely available for all practitioners in this field as a part of the electronic dataset.

### Acknowledgment

This work was supported by the project QM4ST, funded as project No. CZ.02.01.01/00/22_008/0004572 by Programme Johannes Amos Comenius, call Excellent Research. Additionally, this work was partly supported by the project COLOSSE funded by the European Union under Grant Agreement No. 101158464. Computational resources were provided by the e-INFRA CZ project (ID:90254), supported by the Ministry of Education, Youth and Sports of the Czech Republic.

## CRediT authorship contribution statement

**J.Y. Damte**: Methodology, Investigation, Visualization, Writing – original draft. **H. Ataalite**: Methodology, Investigation, Visualization, Writing – original draft. **J. Houska**: Conceptualization, Writing – review & editing.

## Data availability

The data that support the findings of this article are openly available in zenodo repository.